\documentclass[11pt]{article}

\usepackage{fullpage}

\usepackage{nicefrac}
\usepackage{xcolor}
\usepackage{amsmath,amssymb,amsthm,mathtools}
\usepackage{enumitem}
\usepackage{microtype}
\usepackage{soul}
\usepackage{thm-restate}
\usepackage{algorithm}

\usepackage[hidelinks]{hyperref}
\usepackage[capitalize]{cleveref}
\usepackage{tikz,adjustbox}
\usetikzlibrary{arrows.meta,calc,fit,backgrounds}
\usepackage{amsthm}

\newtheorem{theorem}{Theorem}
\newtheorem{lemma}{Lemma}
\newtheorem{corollary}{Corollary}

\newtheorem{definition}{Definition}

\crefname{problem}{Problem}{Problems}
\crefname{contract}{Contract}{Contracts}
\crefname{line}{Line}{Lines}
\Crefname{line}{Line}{Lines}

\usepackage[T1]{fontenc}
\usepackage{newtxtext} 
\usepackage[varvw,vvarbb]{newtxmath}    

\usepackage[noend]{algpseudocode}
\newcommand{\R}{\mathbb{R}}
\newcommand{\boldone}{\mathbb{1}}
\newcommand{\plusminus}{\pm}
\newcommand{\sign}{\text{sgn}}
\newcommand{\expanderMatrixS}{P}

\DeclareMathOperator*{\argmin}{arg\,min}

\newcommand{\ceil}[1]{\mathopen{}\mathclose\bgroup\left\lceil #1\aftergroup\egroup\right\rceil}
\newcommand{\p}[1]{\mathopen{}\mathclose\bgroup\left(#1\aftergroup\egroup\right)}
\newcommand{\set}[1]{\{#1\}}
\newcommand{\abs}[1]{\left\lvert#1\right\rvert}
\newcommand{\norm}[1]{\left\|#1\right\|}

\allowdisplaybreaks

\def\[#1\]{\begin{align*}#1\end{align*}}

\NewDocumentCommand{\numberthis}{om}{%
  \IfNoValueTF{#1}{%
    \refstepcounter{equation}\tag{\theequation}%
  }{%
    \tag{#1}%
  }%
  \label{#2}%
}

\newcommand{\repeatthmname}{}
\newtheorem*{repeatthminner}{\protect\repeatthmname}

\definecolor{linkblue}{RGB}{24, 55, 255}
\hypersetup{colorlinks=true,allcolors=linkblue}

\setlist{nosep,leftmargin=*}
\title{A Faster Deterministic Weak Regularity Lemma}
\author{
    Tudor Ivan \\
    ETH Zürich \\
    \texttt{tuivan@ethz.ch}
   \and
    Adrian Vladu\\
    Georgetown University\\
    \texttt{av1155@georgetown.edu}\\
}
\date{}

\begin{document}
\maketitle

\begin{abstract}
We give a deterministic nearly-linear time algorithm for computing Frieze--Kannan weak
regularity decompositions. For every matrix
$A\in[-1,1]^{n\times n}$ and scalar $0<\varepsilon<1$, the algorithm runs in time
$\widetilde{O}\left(n^2\varepsilon^{-6} +\varepsilon^{-O(1)}\right)$
and outputs a sum of
$O(\varepsilon^{-2}\log^2(1/\varepsilon))$ cut matrices that approximates
$A$ within $\varepsilon n^2$ in cut norm. This improves on the algorithm of Fox,
Lov\'asz, and Zhao, which produces $O(\varepsilon^{-16})$ cut matrices.
Our analysis explicitly casts the proof of the lemma as an instance of $\ell_2$ subgradient descent.
The algorithm combines this viewpoint with an efficient procedure that certifies  lower bounds on the cut norm of a bounded matrix using $O(\log^2(1/\varepsilon))$ cut matrices, along with a
deterministic power method based on universal matrix sparsifiers.

\end{abstract}

%!TEX root = main.tex
\section{Introduction}
\label{sec:introduction}

Regularity lemmas are an important structural tool in graph theory. They assert, in different forms, that every sufficiently large graph can be approximated by a small set of graphs with simple structure. Szemerédi's regularity lemma~\cite{Szemeredi1975Regular} gives a particularly strong decomposition and has had far-reaching applications in extremal and additive combinatorics. Its quantitative cost is enormous, however: the number of parts in the decomposition has tower-type dependence on the accuracy parameter~\cite{Gowers1997LowerBO}. 

To obtain a more manageable dependence on the error, Frieze and Kannan~\cite{frieze96,frieze1999quick} introduced the weak regularity lemma, which relaxes the requirements on the decomposition. The Frieze-Kannan lemma admits a clean linear-algebraic formulation: a matrix with bounded entries is approximated by a sum of few simple matrices while approximately preserving the sum of entries in every submatrix. For a graph adjacency matrix, this means that the approximation preserves the value of every cut, and hence the optimum of problems such as Max Cut and Max Bisection, up to a small additive error. The lemma provides a common framework for approximation schemes for several dense constraint satisfaction problems, since one can optimize over a simpler representation of the instance~\cite{frieze96,frieze1999quick}. It also has broader algorithmic applications~\cite{bodwin2022unified}, including algorithms for Boolean matrix multiplication~\cite{bansal2009}, and connections with boosting, pseudorandomness, and computational indistinguishability~\cite{trevisan2009regularity}.

%For this approach, the runtime is generally exponential in the number of of terms in the decomposition

%The weak regularity lemma admits a very clean linear-algebraic formulation, which is the one we use in this paper.

%It replaces a matrix by a short sum of simple matrices while approximately preserving the sum of entries in every submatrix. For a graph adjacency matrix, this means that the approximation preserves the value of every cut, and hence the optimum of problems such as Max Cut and Max Bisection, up to a small additive error. The lemma gives a common  for approximation schemes for several dense problems: one can optimize over a simpler representation of the instance, with a controlled loss in the objective. For this approach, both the time needed to construct the approximation and the number of terms in it matter.

We express the approximation guarantee in terms of the cut norm. For a matrix $A \in \R^{R \times C}$ and subsets $S \subseteq R$ and $T \subseteq C$, let
\[
    A(S,T) := \boldone_S^\top A \boldone_T,
\]
where $\boldone_S, \boldone_T$ are indicator vectors, and define the cut norm by
\[
    \norm{A}_{\square}
    := \max_{S \subseteq R,\;T \subseteq C}
       \abs{\langle \boldone_S \boldone_T^\top, A\rangle}
     = \max_{S \subseteq R,\;T \subseteq C}
       \abs{A(S,T)}.
\]
A matrix of the form $c\,\boldone_S\boldone_T^\top$ is called a \emph{cut matrix}. Thus, the linear-algebraic weak regularity lemma seeks a sum of few cut matrices whose difference from the input has small cut norm.
The number of terms in such a sum is called the \emph{width}. For $A\in[-1,1]^{n\times n}$ and $0<\varepsilon<1$, the weak regularity lemma shows that there exists a sum $X$ of $O(\varepsilon^{-2})$ cut matrices such that
\[
    \norm{A-X}_{\square}\leq\varepsilon n^2.
\]
%The number of terms is the \emph{width} of the decomposition. 
For a graph with vertex set $V=[n]$, the quantities $A(S,V\setminus S)$ and $X(S,V\setminus S)$ differ by at most $\varepsilon n^2$ for every $S\subseteq V$. For dense unweighted graphs, the optimum of Max Cut is $\Omega(n^2)$, so an additive error on this scale also gives a multiplicative approximation. 

The common refinement of the sets defining $s$ cut matrices has at most $4^s$ parts, and $X$ is constant on each pair of parts. Consequently, a cut value in $X$ depends only on how many vertices are selected from each part. If we replace each block by the average of the entries of $A$ in that block, the resulting matrix $A_{\mathcal P}$ satisfies $\norm{A-A_{\mathcal P}}_{\square}\leq 2\varepsilon n^2$~\cite[Section~5.1]{frieze1999quick}, and the blocks provide what is known as a $2\varepsilon$-Frieze-Kannan regular partition. Thus, the width controls the exponent in the number of parts used to describe the approximation. In applications that optimize over this partition, both the time needed to construct the decomposition and its width therefore matter.

%For the algorithmic problem, we use the dense matrix representation, in which all $n^2$ entries are given explicitly. Thus, nearly-linear time means $\widetilde{O}(n^2)$ time for fixed $\varepsilon$.

A series of works has developed efficient deterministic algorithms for the weak regularity lemma~\cite{Dellamonica2011ADA,dellamonica2014,Fox_2019}, with applications to estimating the number of subgraphs of a given type in a large graph~\cite{Fox_2019}. These algorithms, however, produce decompositions with suboptimal width ($O(\varepsilon^{-7})$ in~\cite{Dellamonica2011ADA} and $O(\varepsilon^{-16})$ in~\cite{Fox_2019}). While the algorithm of Fox-Lov\'{a}sz-Zhao~\cite{Fox_2019} runs in linear time in the explicit matrix input size for fixed $\varepsilon$, the width of the decomposition is far from the existential bound. This raises the question whether one can achieve a decomposition of nearly-optimal width in deterministic nearly-linear time.

%For completeness, we also recall the partition formulation. Let $G=(V,E)$ be an edge-weighted graph with adjacency matrix $A\in\R^{V\times V}$, and let
%$\mathcal{P}=(V_1,\ldots,V_t)$ be a partition of $V$ into nonempty parts. Set
%\[
%    d_{ij}
%    := \frac{A(V_i,V_j)}{|V_i||V_j|},
%\]
%and let $A_{\mathcal{P}}$ be the block-constant matrix whose entries on
%$V_i\times V_j$ equal $d_{ij}$.
%
%\begin{definition}[Frieze--Kannan regularity]
%    The partition $\mathcal{P}$ is \emph{$\varepsilon$-FK-regular} if
%    \[
%        \norm{A-A_{\mathcal{P}}}_{\square}
%%        \leq \varepsilon |V|^2.
 %%   \]
%    Equivalently, for every $S,T\subseteq V$,
%    \[
%        \abs{
%            A(S,T)
%            -\sum_{i,j=1}^t
%             d_{ij}|S\cap V_i||T\cap V_j|
%        }
%        \leq \varepsilon |V|^2.
%    \]
%\end{definition}
%
%The weak regularity lemma states that every graph has an
%$\varepsilon$-FK-regular partition with $2^{O(\varepsilon^{-2})}$ parts. The two formulations are closely related: if $s$ cut matrices approximate $A$, the common refinement of their $2s$ defining sets is an FK-regular partition with at most $4^s$ parts, losing only a constant factor in the error parameter~\cite[Section~5.1]{frieze1999quick}.

\subsection{Our Results}

In this paper, we answer the question in the affirmative. Our main result is the following.

\begin{theorem}[Deterministic weak regularity]
    \label{main:thm}
    Let $A\in[-1,1]^{n\times n}$ and let $0<\varepsilon<1$. There is a deterministic algorithm that runs in time
    \[
        \widetilde{O}\p{
            n^2\varepsilon^{-6}+\varepsilon^{-O(1)}
        }
    \]
    and returns
    \[
        s=O\p{
            \varepsilon^{-2}\log^2(\varepsilon^{-1})
        }
    \]
    triples $(S_i,T_i,c_i)$, with $S_i,T_i\subseteq[n]$ and
    $\abs{c_i}=O(\varepsilon^{-1})$, such that
    \[
        \norm{
            A-\sum_{i=1}^s
              c_i\boldone_{S_i}\boldone_{T_i}^\top
        }_{\square}
        \leq \varepsilon n^2.
    \]
    Here $\widetilde{O}$ suppresses polylogarithmic factors in $n$.
\end{theorem}
%Our construction also guarantees
%\[
%    \sum_{i=1}^s \abs{c_i}
%    =
%    O\p{
%        \varepsilon^{-3}\log^2(\varepsilon^{-1})
%    }.
%\]
%This parameter can be useful in applications that recursively expand over the terms of a weak-regularity decomposition. We do not pursue such applications here.

%The proof makes explicit the connection between weak regularity and $\ell_2$ subgradient descent. The usual squared-distance analysis recovers the existential bound, and continues to work when each step uses an approximate direction. Our main algorithmic contribution is a way to obtain such a direction from an approximate singular vector while expressing it as a short sum of cut matrices. Each step makes enough progress that $O(\varepsilon^{-2})$ steps still suffice. We implement the required spectral computation deterministically using a power method on an expander-based sparsifier.

%%%%%

%%%
Our analysis also gives a modular formulation of weak regularity as an $\ell_2$ subgradient method. This formulation separates the convergence argument from the algorithmic task of finding a suitable update direction. In the language of convex optimization, we run the $\ell_2$ subgradient method on the objective $f(X) =\|A-X\|_{\square}$. Since a subgradient of $f$ can be chosen to be a signed cut matrix, in each step a new cut matrix gets added to our iterate. As the standard convergence analysis shows that $O(\varepsilon^{-2})$ iterations suffice to achieve the target error, the resulting solution will be a sum of $O(\varepsilon^{-2})$ cut matrices. This connection has been used in earlier works~\cite{trevisan2009regularity} and discussed in expository work~\cite{trevisan19online}.

This viewpoint allows us to obtain further generalizations that we discuss in Section~\ref{sec:generalizations}. In particular, for an unweighted graph on $n$ vertices with $m>0$ edges, mirror descent gives an approximation to its adjacency matrix with cut norm error at most $\varepsilon m$. The approximation is obtained by taking the entrywise exponential of a sum of $O(\varepsilon^{-2}\ln(2+n^2/(2m)))$ cut matrices and scaling its entries to sum to $2m$. This parallels developments by~\cite{de2006approximation,FotakisLP16}, which considered the case of approximating non-dense CSPs in subexponential time.

%To explain this viewpoint, recall that the classical proof repeatedly finds a rectangle on which the current residual has large mass and adds the corresponding cut matrix to the approximation. Progress is measured by the squared Frobenius distance to the input matrix.
%In the language of convex optimization, this is precisely an $\ell_2$ subgradient method for the objective
%\[
%    f(X) := \norm{A-X}_{\square}.
%\]

%\begin{theorem}[Weak regularity decomposition]
%    \label{thm:weak_reg_decomposition}
%    Let $A\in[-1,1]^{n\times n}$ and let $0<\varepsilon<1$. There exist
%    \[
%        s=O\p{\varepsilon^{-2}}
%    \]
%    and triples $(S_i,T_i,c_i)$, with $S_i,T_i\subseteq[n]$ and
%    $c_i\in\{-\varepsilon,+\varepsilon\}$, such that
%    \[
%        \norm{
%            A-\sum_{i=1}^s
%              c_i\boldone_{S_i}\boldone_{T_i}^\top
%        }_{\square}
%        \leq \varepsilon n^2.
%    \]
%\end{theorem}
%
%The proof applies $\ell_2$ subgradient descent: since $f(X) = \Vert A-X\Vert_\square$ admits a cut matrix as a subgradient, we can iteratively update $X$ along these directions. The final bound results from the standard convergence analysis of the method which shows that $O(\varepsilon^{-2})$ iterations suffice to achieve the target error. 

The remaining algorithmic task is to compute these updates in nearly-linear time while representing each update by a sum of few cut matrices. Computing a subgradient involves finding a combinatorial rectangle that maximizes the absolute value of the sum of matrix elements, which is NP-hard~\cite{Alon2006CutNorm}. Alon and Naor~\cite{Alon2006CutNorm} obtain a constant-factor approximation through semidefinite programming; while this approach provides a good descent direction, it is too slow for a nearly-linear time algorithm. Previous fast deterministic algorithms use spectral-norm bounds to find a cut matrix~\cite{Dellamonica2011ADA,Fox_2019}, but their bounds on the resulting update lose a polynomial factor in $\varepsilon$.

Our approach avoids this polynomial loss. Rather than insisting that the certificate be a single rectangle, we retain a constant fraction of the spectral certificate and represent it as a sum of
$O(\log^2(\varepsilon^{-1}))$ cut matrices. Consequently, the iterative method still terminates after $O(\varepsilon^{-2})$ updates, while each update contributes only a polylogarithmic number of terms to the final decomposition.

%%% MAIN THM MOVED FROM HERE

%The width in Theorem~\ref{main:thm} is within an
%$O(\log^2(\varepsilon^{-1}))$ factor of the existential bound.
% For graph adjacency matrices, taking a common refinement gives a deterministic construction of a $2\varepsilon$-FK-regular partition with
%$ 2^{O(\varepsilon^{-2}\log^2(\varepsilon^{-1}))}$
%parts. By comparison, the linear-time algorithm of Fox, Lovász, and Zhao~\cite{Fox_2019} produces $O(\varepsilon^{-16})$ cut matrices and hence a partition with
%$2^{O(\varepsilon^{-16})}$ parts.

\subsection{Previous Work}

Frieze and Kannan~\cite{frieze96,frieze1999quick} proved the weak regularity lemma and gave a randomized algorithm with running time
$2^{\widetilde{O}(\varepsilon^{-2})}$ in the dense-graph query model, independent of $n$. It produces an implicit decomposition with $O(\varepsilon^{-2})$ terms. Their proof constructs the decomposition by repeatedly subtracting a cut matrix from the residual.

The first deterministic algorithm was given by Dellamonica, Kalyanasundaram, Martin, R\"{o}dl, and Shapira \cite{Dellamonica2011ADA}. It runs in
$\widetilde{O}(\varepsilon^{-6}n^\omega)$ time and produces a decomposition of width $O(\varepsilon^{-7})$. Their algorithm uses deterministic power iteration and rounds the resulting vectors to find a submatrix of the residual whose entries have a large sum in absolute value. A subsequent work of the same authors~\cite{dellamonica2014} tests regularity using conditions on vertex degrees and numbers of common neighbors. This gives quadratic dependence on $n$, at the expense of a much larger dependence on $\varepsilon$.

Fox, Lovász, and Zhao~\cite{Fox_2019} obtained a deterministic algorithm with running time
$\varepsilon^{-O(1)}n^2$, which is linear in the explicit matrix input size for fixed $\varepsilon$. Their algorithm uses an expander graph to select pairs of rows of the residual and computes their inner products. These inner products are used either to bound the spectral norm or to find a submatrix whose entries have a large sum in absolute value. It returns $O(\varepsilon^{-16})$ cut matrices.

Our algorithm uses an approximate singular vector to construct two vectors, each taking $O(\log(\varepsilon^{-1}))$ distinct nonzero values. Their outer product is therefore a sum of $O(\log^2(\varepsilon^{-1}))$ cut matrices. This matrix has Frobenius norm at most $n$ and inner product $\Omega(\varepsilon n^2)$ with the residual, so $O(\varepsilon^{-2})$ updates suffice. Alon and Naor~\cite{Alon2006CutNorm} give a polynomial-time constant-factor approximation to the cut norm using semidefinite programming. Their algorithm can be used to choose a cut matrix at each iteration, but its running time is too large for a nearly-linear time algorithm.

\subsection{Overview of Our Approach}

\subsubsection{Frieze-Kannan decomposition as an approximate subgradient method}
We apply $\ell_2$ subgradient descent to $f(X)=\norm{A-X}_{\square}$, starting from the zero matrix with step size $\eta=\varepsilon$. The objective is $n$-Lipschitz in the Frobenius norm, and the initial distance to the minimizer $A$ is at most $n$. The standard convergence bound therefore gives a cut-norm error of at most $\varepsilon n^2$ within $O(\varepsilon^{-2})$ iterations.

The method also tolerates approximate subgradients in the following sense. For the residual $R=A-X$, it suffices to find an update direction $\widetilde G$ satisfying $ \norm{\widetilde G}_F \leq n$ and $\langle\widetilde G,R\rangle = \Omega(\varepsilon n^2)$.
With a sufficiently small constant in the step size $\eta=\Theta(\varepsilon)$, the algorithm retains the same iteration bound. Our algorithm therefore needs either to establish that the residual has small cut norm or to compute such a direction as a sum of few cut matrices. We discuss generalizations of this argument in Section~\ref{sec:generalizations}.

\subsubsection{Rounding a singular vector to a sum of cut matrices}
Since $\norm{R}_{\square}\leq n\norm{R}_2$, we can stop once $\norm{R}_2<\varepsilon n$. The spectral algorithm described below either establishes this bound or finds a unit vector $v$ with $\norm{Rv}_2=\Omega(\varepsilon n)$. We use $v$ to construct an update that satisfies the norm and inner-product bounds above.

The main step is to round vectors so that they take only a small number of distinct values. We first apply a rounding procedure to $Rv$ to obtain $\widetilde u$, then apply the same procedure to $R^\top\widetilde u$ to obtain $\widetilde v$. The procedure rescales the vectors, discards small coordinates, and rounds the remaining magnitudes to powers of two. The resulting outer product has Frobenius norm at most $n$ and inner product $\Omega(\varepsilon n^2)$ with the residual, so $O(\varepsilon^{-2})$ updates still suffice.

To bound the number of cut matrices in each update, we maintain the condition that every row and column of $R$ has Euclidean norm at most $\sqrt{n}$. These bounds ensure that each rounded vector takes only $O(\log(\varepsilon^{-1}))$ distinct nonzero values. Grouping coordinates with the same value expresses each rounded vector exactly as a sum of scaled indicator vectors. Their outer product therefore gives $O(\log^2(\varepsilon^{-1}))$ cut matrices per update, and hence a total width of $O(\varepsilon^{-2}\log^2(\varepsilon^{-1}))$.

\subsubsection{Finding the singular vector in deterministic nearly-linear time}
We use power iteration to find the vector needed for rounding. Power iteration needs a starting vector with a nonzero projection onto a singular vector for the largest singular value. We ensure this by running the method from all $n$ coordinate vectors: at least one has inner product of magnitude at least $1/\sqrt{n}$ with that unit singular vector. This gives a constant-factor approximation after $O(\log n)$ power iterations, but using dense matrix-vector products for all $n$ starting vectors would take $\widetilde{O}(n^3)$ time.

To reduce this cost, we use the universal matrix sparsifier of Bhattacharjee, Dexter, Musco, Ray, Sachdeva, and Woodruff~\cite{bhattacharjee2024universalmatrixsparsifiersfast}, which shows that keeping only the matrix entries that exist in the support of an expander, and scaling its edge weights, yields a good approximation of the original matrix. We apply the sparsifier to the positive semidefinite matrix $R^\top R/n$, whose entries are bounded by the column norm invariant, and scale back to obtain a symmetric sparse matrix $R'$ with $O(n\varepsilon^{-4})$ nonzero entries. Its spectral-norm error relative to $R^\top R$ is bounded by a sufficiently small constant multiple of $\varepsilon^2n^2$. We compute only the selected entries of $R^\top R$. Each takes $O(n)$ time as an inner product of two columns, so constructing $R'$ takes $O(n^2\varepsilon^{-4})$ time.

We then run power iteration on $R'R'^\top$ from each coordinate vector, applying the two sparse factors successively. Each matrix-vector multiplication takes $O(n\varepsilon^{-4})$ time, so all $n$ runs take $\widetilde{O}(n^2\varepsilon^{-4})$ time. Among the resulting unit vectors, we choose $v$ maximizing $\norm{R'v}_2$. Together with the sparsification bound, this computation lets us either establish that $\norm{R}_2<\varepsilon n$ or return a vector satisfying $\norm{Rv}_2=\Omega(\varepsilon n)$ for the rounding procedure. It remains to ensure that the row and column norm bounds are preserved when we update the residual, which we show in Section~\ref{sec:invariant_geometric}.

%P roofs omitted from Section~\ref{sec:algorithms} appear in the appendix, along with extensions to non-dense graphs and tensors (Section~\ref{sec:generalizations}).

%!TEX root = main.tex

\section{Preliminaries}
\label{sec:preliminaries}

\subsection{Definitions and Notation}
\label{sec:definitions}
Throughout this paper, we work in the Euclidean space $\R^n$, endowed with the standard dot product. 
We denote its standard basis by $e_1, \cdots e_n$.
Given a matrix $A \in \R^{n \times n}$, we denote by $\norm{A}_2 =~\max_{\norm{x}_2 = 1} \norm{Ax}_2$ the induced matrix norm, also equal to the largest singular value $\sigma_{\max}(A)$.
We denote by $A_i$ the $i$-th row as a vector, and by $(A^\top)_i$ the $i$-th column.
Moreover, we denote the Frobenius norm by $\norm{A}_F = \sqrt{\sum_{i, j}A_{ij}^2}$, which can be thought of as the $\ell_2$ norm of the linearization of $A$.

Throughout this paper, we consider graphs $G = (V, E)$ where the vertex set is $V = [n]$.
We define cut vectors as  vectors in $\{0, 1\}^{n}$.
For any subset of nodes $S \subseteq V$, we denote by $\boldone_S$ the cut vector
which has $1$ at the indices in $S$, and $0$ otherwise.

\subsection{Subgradient Method}
The \emph{subgradient method} is an iterative algorithm used for optimizing convex non-differentiable functions.
Particularly attractive are its simplicity and dimension-free convergence guarantees. 
We first introduce the notation and some useful lemmas and refer to \cite{bubeck2015convexoptimizationalgorithmscomplexity} for further details.
\begin{definition}[Subgradients]
    Let  $f: \R^n \to \R$, and let $x\in\R^n$. We say that $g \in \R^n$ is a subgradient of $f$ at $x$ if for any $y \in \R^n$ one has
    \begin{align*}
        f(x) - f(y) \leq \langle g, x - y \rangle
    \end{align*}
    The set of all subgradients of $f$ at $x$ is denoted by $\partial f(x)$.
 \end{definition}
We know that if $f$ is a convex function defined on a convex set, then it admits subgradients at all points. In order to be able to obtain dimension-independent convergence bounds on iterative methods for continuous convex functions, we require that they satisfy certain promises. In our case we assume that the functions we are minimizing are Lipschitz.
\begin{definition}
    Let $f : \R^n \to \R$ be a convex function. Then $f$ is $L$-Lipschitz with respect to a norm,  if
       $ \abs{f(x) - f(y)} \leq L\norm{x - y}$
     for all $x,y \in \R^n$. Equivalently, for all  $x\in \R^n$ and for all $g \in \partial f(x)$, one has that  $\norm{g}_* \leq L$, where 
     $\norm{}_*$ is the dual norm.
 
 \end{definition}

Now we are ready to introduce the subgradient method. Let  $f: \R^n\to \R$ be  a convex $L$-Lipschitz function, 
and let  $x^* \in \argmin\limits_{x \in \R^n} f(x)$ be a minimizer. Given an initial point $x_0 \in \R^n$ such that $\norm{x^* - x_0}_2\leq R$ for some scalar $R$, we define the subgradient descent iteration:
\begin{equation}
    x_{t + 1} = x_t - \eta g_t, \label{eq:subgradient_iteration}
\end{equation}
where $g_t \in \partial f(x_t)$.

\begin{lemma}[Subgradient descent]
\label{lem:subgradient_descent}
Let $f:\R^n\to\R$ be an $L$-Lipschitz function w.r.t. $\ell_2$, let  a target point $x^* \in \R^n$, and let an initial point $x_0 \in \R^n$ such that $\norm{x_0 - x^*}_2\leq R$ for some scalar $R$.
  For all $\varepsilon > 0$, there exists a scalar $s \leq \ceil{\frac{R^2 L^2}{\varepsilon^2}}$  such that the $s^{th}$ iterate of subgradient descent 
~\eqref{eq:subgradient_iteration} 
satisfies
$\langle g_s, x_s - x^*\rangle \leq \varepsilon$,
for some $g_s \in \partial f(x_s)$. Furthermore, $x_s$ can be expressed as a sum of subgradients:
\[
x_s = x_0 - \frac{\varepsilon}{L^2} \sum_{i=0}^{s-1} g_i\,,
\]
where $g_i \in \partial f(x_i)$ for all $i$.

\end{lemma}
It is easy to verify that whenever $f$ is convex, this lemma directly implies the standard subgradient descent guarantee. Indeed, by convexity we have that for any $x$ and $g\in \partial f(x)$, $f(x) - f(x^*) \leq \langle g, x-x^* \rangle$. Therefore, by letting $x^*$ be a global minimizer, the output guarantee shows that $x_s$ is a point with small error in function value. We provide the proof of the lemma below.
\begin{proof}
We use the squared $\ell_2$ distance to the target, $\|x_t - x^*\|_2^2$, as the potential function. We see that in the $(t+1)^{th}$ iteration we have:
\[
\norm{x_{t + 1} - x^*}_2^2 = \norm{x_t - \eta {g}_t - x^*}_2^2  = \norm{x_t - x^*}_2^2 - 2 \eta \langle {g}_t, x_t - x^* \rangle + \eta^2 \norm{{g}_t}_2^2\,.
\]
We can now show that unless the  term  $\langle {g}_t, x_t - x^* \rangle \leq \varepsilon$, in which case we are done,
the potential function decreases significantly. Indeed, provided that $\langle {g}_t, x_t - x^* \rangle  \geq \varepsilon $, we have that
\[
\norm{x_{t + 1} - x^*}_2^2 \leq \norm{x_t - x^*}_2^2 - 2 \eta{\varepsilon} + \eta^2 L^2\,,
\]
where we used the fact that $f$ is $L$-Lipschitz, which equivalently implies an upper bound on the subgradient norm.
Setting $\eta=\varepsilon/L^2$, we obtain
\[
\norm{x_{t + 1} - x^*}_2^2 \leq \norm{x_t - x^*}_2^2 - \varepsilon^2/L^2\,.
\]
Since $\norm{x_{0} - x^*}_2^2 \leq R^2$ by definition, this event can occur at most $s = \ceil{\frac{R^2 L^2}{\varepsilon^2}}$ times, which yields the desired convergence bound. Finally, we notice that by the definition of the subgradient iteration~\eqref{eq:subgradient_iteration}, each iterate can be expressed in terms of $x_0$ plus at most $s$  subgradient updates.
\end{proof}

%!TEX root = main.tex

\section{Frieze-Kannan Regularity via Subgradient Descent}
\label{sec:existence}
In order to motivate the algorithmic section, we start by giving an alternative proof of existence for Theorem~\ref{thm:weak_reg_decomposition}.

\begin{theorem}[Weak regularity decomposition]
    \label{thm:weak_reg_decomposition}
    Let $A\in[-1,1]^{n\times n}$ and let $0<\varepsilon<1$. There exist
    $s=O\p{\varepsilon^{-2}}$    
    and triples $(S_i,T_i,c_i)$, with $S_i, T_i\subseteq[n]$ and
    $c_i\in\{-\varepsilon,+\varepsilon\}$, such that $        \norm{A-\sum_{i=1}^s c_i\boldone_{S_i}\boldone_{T_i}^\top}_{\square}\leq \varepsilon n^2$.
    
\end{theorem}

\begin{proof}
Our goal is to apply the subgradient descent method, Lemma~\ref{lem:subgradient_descent}, for which we need to introduce an objective function and some subgradient rule.
Consider the function $f : \R^{n \times n} \to \R$ defined by
\begin{align*}
f(X) &= \norm{A - X}_{\square} = \max_{S, T \subseteq V} \abs{\langle A - X, \boldone_S \boldone_T^\top \rangle}.
\end{align*}
It is convex and achieves its minimum at $f(A) = 0$. 
Moreover, it
is the pointwise maximum of finitely many affine functions, each corresponding to a rectangle and a choice of sign.
By the subgradient rule for a pointwise maximum, its subdifferential $\partial f(X)$ is the convex hull of the signed indicator cut matrices that attain the maximum:
\begin{equation}
\label{eq:subgradients_def}
    \partial f(X) = \mathrm{Conv}\Bigl\{\,(-1)^s \,\boldone_S \boldone_T^\top
\;\Big|\; s \in \{0,1\},\; S,T \subseteq V;  \langle X - A,\,(-1)^s\boldone_S \boldone_T^\top \rangle = f(X)\;
\Bigr\}.
\end{equation}
Observe that in Lemma~\ref{lem:subgradient_descent} we work with vectors and their $\ell_2$ norm, which for matrices becomes the Frobenius norm.
In addition, notice that all $\plusminus 1$ indicator cut matrices which define the $\partial f(X)$ polytope are bounded in Frobenius norm by $n$, hence all subgradients are bounded by $n$ in $\ell_2$ norm.
This implies that $f$ is $n$-Lipschitz w.r.t. the $\ell_2$ norm.

Choosing $X_0$ to be the $\mathbb{0}$ matrix, we have that $\norm{A - \mathbb{0}}_F \leq n$ because the entries of $A$ are bounded in magnitude by $1$. 
Hence, the initial $\ell_2$
distance is at most $n$.

Therefore, we apply Lemma~\ref{lem:subgradient_descent} to 
$f$ (with $L = n$, $R = n$, $X_0 = \mathbb{0}$) for error term $\varepsilon n^2$, so that the step size is $\eta = \frac{\varepsilon n^2}{ L^2} = \varepsilon$. Note that the minimizer of $f$ is the input matrix $A$, since $f(A) = 0$. 
Per~\eqref{eq:subgradients_def}, at each iteration $i$ we choose the
subgradient $g_i = \plusminus \boldone_{S_i} \boldone_{T_i}^\top$, where the sign is chosen such that $\langle X_i - A, g_i \rangle$ equals $f(X_i)$.

By Lemma~\ref{lem:subgradient_descent} after at most $s = O(\frac{n^2 n^2}{\varepsilon^2 n^4}) = O(\varepsilon^{-2})$ iterations, 
we construct an iterate $X_s$ of the form
\[
X_s = \varepsilon \sum_{i \in [s]} \plusminus \boldone_{S_i} \boldone_{T_i}^\top\,,
\]
which satisfies
\[
\langle g_s, X_s - A \rangle \leq \varepsilon n^2\,,
\]
and thus $\|X_s - A\|_\square \leq \varepsilon n^2$, which is what we needed.
\end{proof}

%!TEX root = main.tex

\section{An Improved Deterministic Algorithm}
\label{sec:algorithms}
The main difficulty in transforming Section~\ref{sec:existence} into an 
algorithmic
variant is computing a subgradient~\eqref{eq:subgradients_def}, which is NP-hard~\cite{Alon2006CutNorm}.
Fortunately, subgradient descent is robust to approximation error, and tolerates even a weaker, approximate notion of subgradient -- rather than requiring it to be exact, it only needs to certify a lower bound on the distance to optimality in function value, up to a multiplicative factor. In our case, the required alternative is stated in Lemma~\ref{lem:final_approx}: either certify that the residual has small cut norm or return a bounded-norm update with a sufficiently large inner product with the residual. This leads to our main algorithmic contribution, Theorem~\ref{main:thm}.

Invoking this argument suffices to obtain a polynomial time decomposition of width $O(\varepsilon^{-2})$, simply by using Alon and Naor's approximation algorithm for the cut norm~\cite{Alon2006CutNorm}, which gives a constant factor approximation.  This can also be derandomized using standard techniques~\cite{mahajan1999derandomizing}, but since at its core it relies on SDP rounding, the resulting algorithm would have a higher running time than we can afford.
Our algorithm matches this width up to a factor $O(\log^2\varepsilon^{-1})$,
while running in nearly-linear time.

We pay the extra polylogarithmic factor in width since the certificate our efficient algorithm returns is a sum of cut matrices rather than a single one. Similarly to previous results~\cite{Dellamonica2011ADA,Fox_2019}, we use the spectral norm to provide upper bounds on the cut norm, since the former is much faster to compute. One of our crucial contributions is a self-contained rounding procedure that converts approximate singular vectors into cut matrices.

%use the spectral norm to provide upper of we obtain it from the spectral norm, which
%approximates the cut norm well enough while being much faster to compute. The difference is
%in how we round the resulting singular vector back to cut matrices.

Throughout this section we work with a matrix $R \in \R^{n \times n}$, which in our algorithm is the
residual $A - X_t$ at iteration $t \geq 0$ of the subgradient method.
\begin{lemma}[Relation between spectral norm and cut norm]
    \label{lem:spectral_cut_norm_relation}
    Let $R \in \R^{n \times n}$. Then, we have that $$\norm{R}_2 \geq \frac{\norm{R}_{\square}}{n}.$$
\end{lemma}
\begin{proof}
By definition, we have
\[
\norm{R}_{2} = \max_{\norm{x}_2 = \norm{y}_2 = 1} x^\top R y 
\geq \max_{\varnothing\ne S, T \subseteq [n]} \abs{\p{\frac{\boldone_S}{\sqrt{\abs{S}}}}^\top R \frac{\boldone_T}{\sqrt{\abs{T}}}}
\geq \max_{S, T \subseteq [n]} \frac{ \abs{\boldone_S^\top R \boldone_T}}{n} 
\geq \frac{\norm{R}_{\square}}{n}\,.
\]
\end{proof}

In Section~\ref{sec:spectral_norm_approx} we provide an algorithm that approximates  the spectral norm in deterministic  $\widetilde{O}_\varepsilon(n^2)$ time. To achieve this we use a deterministic power iteration on a sparsified matrix.
%Here, efficient derandomization demands sacrifices, since a much better dependency on $\varepsilon$ could be achieved by replacing this part with a more standard power iteration, which runs in deterministic time $O_{\varepsilon}(n^{\omega})$.

The next important component of the algorithm will be rounding the large right singular vector obtained via the power iteration to cut vectors (Lemma~\ref{lem:main_convert_singular_cut_geometric}). This requires some control
on the entries in the matrix. We achieve it by maintaining the following invariant.

\paragraph{Matrix invariant.} We maintain the following bounds on the $\ell_2$ norm of the rows and columns of $R$, for every $i\in[n]$:
\begin{equation}
\begin{aligned}
  \max\left\{  \norm{R_i}_2 ,  \norm{(R^\top)_i}_2\right\} \leq \sqrt{n}.
\end{aligned}
\label{eq:bounded_line_col_norms}
\end{equation}
This holds at the beginning (since input entries are bounded in magnitude by $1$).
We show that we maintain this invariant across all iterations (Lemma~\ref{lem:maintain_invariant_geometric}).

\subsection{Fast Deterministic Certification of the Spectral Norm via Universal Matrix Sparsifiers}
\label{sec:spectral_norm_approx}
In this section we propose a deterministic version of the power iteration method for quickly approximating
the spectral norm.
The power method is an algorithm for approximating the largest eigenvalue and eigenvector. The basic approach is to initialize with a random vector $b_0$,
then iterate $b_{k+1} =  \frac{M b_k}{\norm{M b_k}}$, which amplifies the component along the largest eigenvector the most.
We refer to~\cite{kuczynski1992poweriteration}
for a more comprehensive analysis of the method.

A crucial component of the power method is initializing with a random vector, which contains a significant component of the largest eigenvector with high probability. We expect the length of the projection to be $1/\sqrt{n}$, and this gets amplified in each iteration. Unfortunately, initializing with an arbitrary vector is doomed to fail, since it may simply be orthogonal to the large eigenspaces, which the iteration would then never reveal.

To derandomize, we can initialize instead with all $n$ basis vectors, so that at least one has a significant component along the largest eigenvector. Since a properly initialized power method requires $\widetilde{O}(1)$ matrix-vector multiplications, each taking $O(n^2)$ time on a dense matrix, this costs $\widetilde{O}(n^3)$ in total, already worse than the $O(n^\omega)$ of computing the largest eigenvector by fast matrix multiplication.

However one can speed up this process by \textit{sparsifying} the input matrix. Indeed, provided we have access to a sparse matrix which appropriately approximates the original matrix, we can use it to save a factor of roughly $n$ in the time required to execute each power iteration. Good sparsifiers for the matrices we operate with exist~\cite{cohen2015uniform}, but  their construction still requires at least one linear system solve, which in general needs time $O(n^\omega)$. Fortunately, our sparsifier requirements are much weaker than in the standard setting, since we only care about approximating the largest eigenvector, so a good bound on the approximation error in spectral norm suffices.

To this end
we can leverage the results of Bhattacharjee-\allowbreak Dexter-\allowbreak Musco-\allowbreak Ray-\allowbreak Sachdeva-\allowbreak Woodruff \cite{bhattacharjee2024universalmatrixsparsifiersfast}, 
which prove that superimposing the input graph with an expander, and scaling weights appropriately, yields strong error guarantees, thus showing that expander graphs are universal spectral sparsifiers for positive semidefinite matrices. This approach parallels that of~\cite{Fox_2019}, who  use expanders in a more ad-hoc fashion, to speed up their algorithm.

\begin{theorem}[Universal sparsifier, \cite{bhattacharjee2024universalmatrixsparsifiersfast}, Theorem 1]
\label{thm:spectral_sparsification}
There exists a subset $S$ of $s = O\p{n/\delta^2}$ entries of $[n] \times [n]$ such that,
letting $\expanderMatrixS \in \R^{n \times n}$ have $\expanderMatrixS_{ij} = \frac{n^2}{s}\,$ for $(i,j)\in S$ and
$\,\expanderMatrixS_{ij}=0$ otherwise, simultaneously for all bounded PSD matrices $A\in [-1, 1]^{n\times n}$, 
we have $\,\norm{A - A \circ \expanderMatrixS}_2 \leq \delta n$. Here $\circ$ denotes the entrywise product.
\end{theorem}

 In particular, as mentioned in \cite{bhattacharjee2024universalmatrixsparsifiersfast}, $S$ 
can be the edge set of a Ramanujan spectral expander graph \cite{lubotzky1988ramanujan,margulis1973explicit}
with degree $d = O(\frac{1}{\delta^2})$. 
This can be constructed deterministically in 
$\widetilde{O}(nd + \text{poly}(d))$ time~\cite{bhattacharjee2024universalmatrixsparsifiersfast,alon2020explicitexpandersdegreesize}.
Crucially, we only need to construct it once, at the beginning of our algorithm, and then reuse it to 
construct spectral sparsifiers for any PSD matrix. We construct it with $\delta = \frac{\varepsilon^2}{16}$.
Our algorithm then sparsifies $R^\top R$ with $\expanderMatrixS$ and runs power iteration on the result from each of the $n$ basis vectors, keeping the vector with the largest image.

To analyze power iteration, we use the following guarantee.
\begin{lemma}[\cite{bhattacharjee2024universalmatrixsparsifiersfast}, full version, Lemma~5]
\label{lem:power_iter}
Let $M \in \R^{n \times n}$ be a matrix with largest singular value $\sigma_{\max}(M)$ and 
associated left singular vector $u_{\max}$. 
Let $y$ be a unit vector where $\langle u_{\max}, y \rangle \geq \frac{1}{\sqrt{n}}$, and let $0 < \alpha < 1$.
Then, for $t = O\left(\frac{\log(n/\alpha)}{\alpha}\right)$, if we set
$z_y = \frac{(M M^\top)^t y}{\norm{(M M^\top)^t y}_2}$,
\[
\norm{M^\top z_y}_2 \geq (1 - \alpha) \sigma_{\max}(M).
\]
\end{lemma}

Combining this guarantee with the sparsifier of Theorem~\ref{thm:spectral_sparsification}, applied to $R^\top R$, gives the following lemma.

\begin{lemma}[Deterministic spectral norm approximation]
\label{lem:approx_spectral}
    Given $R \in \R^{n \times n}$ with bounded rows and columns as in~\eqref{eq:bounded_line_col_norms} and $0 < \varepsilon < 1$, as well as a universal sparsifier $\expanderMatrixS$ for $\delta = \frac{\varepsilon^2}{16}$,
    there exists an $\widetilde{O}(n^2\varepsilon^{-4})$ deterministic time algorithm which does one of the following:
    \begin{itemize}
        \item Correctly states that $\norm{R}_2 < \varepsilon n$.
        \item Produces a unit vector $v$ such that $\norm{R v}_2 \geq \frac{\varepsilon n}{16}$.
    \end{itemize}
\end{lemma}
\begin{proof}

We start by describing the algorithm.
Given $R$, we construct $R' = R^\top R \circ \expanderMatrixS$ the spectral norm sparsifier, per
Theorem~\ref{thm:spectral_sparsification} (with $\delta = \frac{\varepsilon^2}{16}$).
Then, for each vector $e_i, i \in [n]$ of the canonical basis, we compute 
its power iteration for $t = {c \log{\p{2n}}}$ iterations, where $c$ 
is a sufficiently large constant. 
That means we compute $v_i = \frac{(R' R'^\top)^t e_i}{\norm{(R' R'^\top)^t e_i}_2}$ 
(as per Lemma \ref{lem:power_iter} with error parameter $\alpha = 1/2$)
and store $v$ the vector which maximizes $\norm{R'v_i}_2$ among all $i \in [n]$.
If $\norm{R'v}_2 \leq \frac{5 \varepsilon^2 n^2}{16}$, state that $\norm{R}_2 < \varepsilon n$.
Otherwise, produce $v$.

\paragraph{Correctness}
We aim to sparsify $R^\top R$, which is positive semidefinite.
Moreover, since $R$ has bounded rows and columns, by Cauchy-Schwarz we have for all $i, j \in [n]$ that 
\[
    \abs{\p{R^\top R}_{i,j}}^2 = \abs{\langle (R^\top)_i, (R^\top)_j \rangle}^2 \leq \norm{(R^\top)_i}_2^2 \cdot \norm{(R^\top)_j}_2^2 \leq n^2.
\]
Hence, the entries of $R^\top R$ are bounded in magnitude by $n$.
Thus, $\frac{1}{n} R^\top R$ is a bounded (by $1$) PSD matrix, so we can apply Theorem~\ref{thm:spectral_sparsification} with $\delta = \frac{\varepsilon^2}{16}$ to get
\begin{equation*}
    \norm{\frac{1}{n} R^\top R - \frac{1}{n} \p{R^\top R} \circ \expanderMatrixS}_2 \leq \frac{\varepsilon^2}{16}n\,.
\end{equation*}
Multiplying by $n$ and writing $R' = R^\top  R \circ \expanderMatrixS$ we get
\begin{equation}
    \label{eq:spectral_norm_inequality}
    \norm{R^\top  R - R'}_2 \leq \frac{\varepsilon^2 n^2}{16}.
\end{equation}
Importantly, note that $\abs{\norm{R^\top  R}_2 - \norm{R'}_2} \leq \norm{R^\top  R - R'}_2$ and that 
$\norm{R^\top  R}_2 = \norm{R}_2^2 = \sigma_{\max}^2(R)$.
Combined with equation~\eqref{eq:spectral_norm_inequality} this implies
\begin{equation}
    \label{eq:singular_value_ineq}
    \abs{\sigma_{\max}^2(R) - \sigma_{\max}(R')} \leq \frac{\varepsilon^2 n^2}{16}.
\end{equation}
The next step in the algorithm is to compute some approximation of $\sigma_{\max}(R')$.
To do so, we use the power iteration method. Using the same notation as in Lemma \ref{lem:power_iter},
let $u_{\max}$ be the left singular vector of $R'$ associated to $\sigma_{\max}(R')$.
 Decomposing $u_{\max}$ in the canonical basis $e_i$,
we have
\begin{align*}
    1 &= \langle u_{\max}, u_{\max} \rangle =  \langle u_{\max}, \sum_{i \in [n]} \langle u_{\max}, e_i \rangle e_i \rangle \\
    &= \sum_{i \in [n]} \langle u_{\max}, e_i \rangle^2
\end{align*}
which implies that there exists some $e_j, j \in [n]$ unit vector such that
$\abs{\langle u_{\max}, e_j \rangle} \geq \frac{1}{\sqrt{n}}$, and as $u_{\max}$ is determined up to sign,
we may assume $\langle u_{\max}, e_j \rangle \geq \frac{1}{\sqrt{n}}$.
Since we found this unit vector, we apply Lemma~\ref{lem:power_iter}
(with its error parameter $\alpha = \frac{1}{2}$) and find $v_j$
such that $\norm{R'^\top  v_j}_2 \geq~\frac{1}{2} \sigma_{\max}(R')$.
Note that $R'$ is symmetric as the Hadamard product of two symmetric matrices, so $R'^\top  = R'$.
Importantly, this means that the $\norm{R'v}_2$ which we find in the algorithm is at least as large as $\norm{R'v_j}_2$.
Hence
\begin{equation}
    \label{eq:norm_sigma_half}
    \norm{R' v}_2 \geq \frac{1}{2} \sigma_{\max}(R').
\end{equation}
Remark that $\norm{v}_2 = 1$.
We now distinguish the two cases from the algorithm.
\begin{enumerate}
    \item If $\norm{R' v}_2 \leq \frac{5}{16} \varepsilon^2 n^2$. We have from inequalities
    \eqref{eq:singular_value_ineq} and \eqref{eq:norm_sigma_half} that
    \begin{align*}
    \norm{R'v}_2 \geq \frac{1}{2} \sigma_{\max}(R') \geq \frac{1}{2} \p{ \sigma_{\max}^2(R) - \frac{1}{16} \varepsilon^2 n^2}
    \end{align*}
    which implies that
    \begin{align*}
    \sigma_{\max}^2(R) \leq \frac{11}{16} \varepsilon^2 n^2 < \varepsilon^2 n^2.
    \end{align*}
    Thus, since $\sigma_{\max}(R) \geq 0$ we have that $\sigma_{\max}(R) < \varepsilon n$, so the output of the algorithm 
    is correct.
    \item If $\norm{R' v}_2 \geq \frac{5}{16} \varepsilon^2 n^2$.
    We have, from the definition of the spectral norm and inequality~\eqref{eq:singular_value_ineq}
    \begin{align*}
    \norm{R' v}_2 \leq \sigma_{\max}(R') \leq \sigma_{\max}^2(R) + \frac{1}{16} \varepsilon^2 n^2
    \end{align*}
    which, combined with $\sigma_{\max}(R) \geq 0$, leads to
    \begin{equation}
        \label{eq:big_singular_value1}
    \frac{1}{2} \varepsilon n \leq \sigma_{\max}(R).
    \end{equation}
    Now, again by inequalities \eqref{eq:singular_value_ineq} and \eqref{eq:norm_sigma_half} we get that
    $\norm{R' v}_2 \geq \frac{1}{2} \sigma_{\max}^2(R) - \frac{1}{32} \varepsilon^2 n^2$.
    Moreover, by the definition of the spectral norm and inequality
    \eqref{eq:spectral_norm_inequality} we have
    \begin{align*}
        \norm{R^\top  R v - R'v}_2 \leq \norm{R^\top  R - R'}_2 \norm{v}_2 \leq \frac{1}{16} \varepsilon^2 n^2
    \end{align*}
    which implies that $\norm{R^\top  R v}_2 \geq \norm{R' v}_2 - \frac{1}{16} \varepsilon^2 n^2$.
    Hence, combining with the previous lower bound on $\norm{R' v}_2$, we get that
    \begin{align*}
        \norm{R^\top R v}_2 \geq \frac{1}{2} \sigma_{\max}^2(R) - \frac{3}{32} \varepsilon^2 n^2.
    \end{align*}
    In addition, $\norm{R^\top  R v}_2 \leq \norm{R^\top }_2 \norm{R v}_2 \leq \sigma_{\max}(R) \norm{R v}_2$.
    Plugging this into the last equation, dividing by $\sigma_{\max}(R) > 0$ and applying inequality~\eqref{eq:big_singular_value1} yields
    \begin{align*}
        \norm{R v}_2 &\geq \frac{1}{2} \sigma_{\max}(R) - \frac{3}{32} \varepsilon^2 n^2 \frac{1}{\sigma_{\max}(R)} \\
                    &\geq \frac{1}{4} \varepsilon n - \frac{3}{16} \varepsilon n \geq \frac{1}{16} \varepsilon n.
    \end{align*}
    Hence, returning the vector $v$ proves the correctness of the second case.
\end{enumerate}
\paragraph{Running time}
We assume  $\expanderMatrixS$ is given at the beginning of our algorithm and then reuse it, since we do not change the accuracy. 
For $\delta = \frac{\varepsilon^2}{16}$
it is a sparse matrix, with $s = O(n \varepsilon^{-4})$ nonzero entries.
Therefore, constructing $R' = R^\top  R \circ \expanderMatrixS$ takes $O(n^2 \varepsilon^{-4})$ time, as we only need to compute $R^\top  R$ 
at $s$ indices, for which we have to sum over $n$ positions.

For the runtime of the power method, for each vector $e_i$ of the canonical basis
we need to compute for $t = O(\log n)$, the vector $v_i = (R' R'^\top)^t e_i$ (and then its norm, but these are lower order terms $O(n)$).
Note again that $R' = R'^\top $ and that multiplying $R'$, a sparse matrix with $s$ nonzero entries, 
with any vector can be done in $s = O(n \varepsilon^{-4})$ time. Therefore, $v_i$ can be computed using 
$2t$ matrix-vector multiplications in 
$O(n \varepsilon^{-4} \log n)$ time. Since we need to do so for $n$ vectors,
we obtain the total runtime $O(n^2 \varepsilon^{-4} \log n)$.
\end{proof}

\subsection{Converting a Singular Vector to Cut Vectors}
\label{sec:rounding_geometric}
In this part, we round the large right singular vector obtained via
Lemma~\ref{lem:approx_spectral} to cut vectors, such that the resulting sets witness a violation of weak regularity,
yielding the approximate descent direction~\eqref{eq:subgradients_def} needed at each step of the iteration of Section~\ref{sec:existence}.
Rounding onto a geometric grid of $L = O(\log \varepsilon^{-1})$ magnitude levels costs only a constant
factor, at the price of $L^2$ cut matrices per step.
This is formalized in the following lemma.
\begin{lemma}
    \label{lem:main_convert_singular_cut_geometric}
    Given a unit vector $v$ such that $\norm{R v}_2 \geq \frac{1}{16} \varepsilon n$, where $R$ has bounded rows and columns as in~\eqref{eq:bounded_line_col_norms},
    one can find, in $O(n^2)$ deterministic time, vectors $\widetilde u, \widetilde v$ with $\norm{\widetilde u}_2, \norm{\widetilde v}_2 \leq \sqrt{n}$,
    each taking at most $L = O(\log \varepsilon^{-1})$ distinct nonzero values, such that
    $\langle \widetilde u \widetilde v^\top, R \rangle \geq \frac{1}{C} \varepsilon n^2$ for some positive constant $C \in \R$ (independent of $\varepsilon$ and $n$).
\end{lemma}
The nonzero coordinate magnitudes of $\widetilde u, \widetilde v$ lie in the $n$-independent grid $\set{\frac{1}{2} \cdot 2^{k} : k \geq 0} \cap [\frac{1}{2}, O(\varepsilon^{-1})]$.
Denoting by $a_1, \ldots, a_L$ the signed levels of $\widetilde u$ and by $b_1, \ldots, b_L$
those of $\widetilde v$, and setting
$S_i = \set{k : \widetilde u_k = a_i}$ and $T_j = \set{k : \widetilde v_k = b_j}$, which may well be empty for some levels, we have
$\widetilde u = \sum_{i \in [L]} a_i \boldone_{S_i}$ and $\widetilde v = \sum_{j \in [L]} b_j \boldone_{T_j}$, so that
\begin{align*}
     \widetilde u \widetilde v^\top = \sum_{i, j \in [L]} a_i b_j \boldone_{S_i} \boldone_{T_j}^\top \enspace.
\end{align*}

The proof of Lemma~\ref{lem:main_convert_singular_cut_geometric} rests on two ideas.
First, we show that a nonnegative vector of $\ell_2$ norm $\sqrt{n}$ can be rounded onto a geometric grid while retaining a constant fraction of its mass
(Definition~\ref{def:geometric_round}, Lemma~\ref{lem:geometric_round}).
Then, we show that for matrices $R$ satisfying the matrix invariant, this rounding turns any vector $z$
with $\norm{Rz}_2$ large into a witness $\widetilde w$ with $\langle \widetilde w z^\top, R \rangle$ large,
losing only a further constant factor (Lemma~\ref{lem:round_geometric}). Applying the rounding function $G$
twice, once against $R$ and once against $R^\top$, then yields Lemma~\ref{lem:main_convert_singular_cut_geometric}
almost directly.

\begin{definition}
    \label{def:geometric_round}
    The function $G : \R_+^n \to \R_+^n$ is defined entrywise, for all $i\in[n]$, by
    \begin{align*}
        G(x)_i =
        \begin{cases}
        \frac{1}{2} \cdot 2^{t_i}, & \text{where } t_i \geq 0 \text{ is the largest integer such that } \frac{1}{2} \cdot 2^{t_i} \leq x_i \\
        0, & \text{if } x_i < \frac{1}{2}
        \end{cases}
        \;.
    \end{align*}
\end{definition}
Note that $G(x)$ takes at most $L = O\p{\log \norm{x}_{\infty}}$ distinct nonzero values,
and is computed in $O(nL)$ time.

\begin{lemma}
    \label{lem:geometric_round}
    Let $x \in \R_+^n$ with $\norm{x}_2 = \sqrt{n}$. Then
    $\langle G(x), x \rangle \geq \frac{3}{8} n$.
\end{lemma}
\begin{proof}
By the definition of $G$, any entry $x_i \geq \frac{1}{2}$ satisfies $G(x)_i \leq x_i < 2\, G(x)_i$,
so that $G(x)_i \geq \frac{x_i}{2}$. Hence
\begin{align*}
    \langle G(x), x \rangle = \sum_{x_i \geq 1/2} G(x)_i \cdot x_i
    \geq \frac{1}{2} \sum_{x_i \geq 1/2} x_i^2
    = \frac{1}{2}\p{n - \sum_{x_i < 1/2} x_i^2}
    \geq \frac{1}{2}\p{n - \frac{n}{4}} = \frac{3}{8} n \enspace,
\end{align*}
using that $\norm{x}_2^2 = n$, and that each of the entries below $\frac{1}{2}$, of which there are at most $n$,
contributes less than $\frac{1}{4}$.
\end{proof}

Applying this rounding scheme to the large singular vector, scaled correctly, gives the following lemma.
\begin{lemma}
    \label{lem:round_geometric}
    Let $z \in \R^n$ with $\norm{z}_2 \leq \sqrt{n}$ be such that $\norm{R z}_2 \geq \frac{1}{C} \varepsilon n^{3/2}$ for some positive constant $C \in \R$ (independent of $\varepsilon$ and $n$),
     and $R$ with bounded rows and columns as in~\eqref{eq:bounded_line_col_norms}.
     Then, for $L=O(\log \varepsilon^{-1})$, there exists an algorithm which, given the vector $Rz$, computes in deterministic time
     $O(n L)$ a vector $\widetilde w$ such that the following hold:
     \begin{itemize}
        \item $\langle \widetilde w z^\top, R \rangle \geq \frac{1}{4C} \varepsilon n^2$,
        \item $\norm{\widetilde w}_2 \leq \sqrt{n}$, 
        \item $\widetilde w$ takes at most $L$ distinct nonzero values with the same sign.
     \end{itemize}
\end{lemma}
\begin{proof}
    Write $Rz = (Rz)^+ + (Rz)^-$ for its strictly positive and strictly negative parts.
    Without loss of generality $\norm{(Rz)^+}_2 \geq \norm{(Rz)^-}_2$, as otherwise we run the algorithm
    on $-z$ and negate the vector it returns, which changes neither $\norm{z}_2$, $\norm{Rz}_2$, nor the conclusion.
    As the two parts have disjoint supports, restricting to $(Rz)^+$ then costs only a $\sqrt{2}$ factor.

    We start by describing the algorithm.
    We rescale $(Rz)^+$ to $\ell_2$ norm $\sqrt{n}$, the scale Lemma~\ref{lem:geometric_round} expects, and round it:
    \begin{align*}
        w &= \frac{\sqrt{n}}{\norm{(Rz)^+}_2} (Rz)^+ \,,\\
        \widetilde w &= G(w) \enspace.
    \end{align*}
    Running time is $O(nL)$, dominated by computing $G$, so we are left with proving correctness.

    We start by bounding the number of distinct values of $\widetilde w$.
    Every entry of $Rz$ satisfies $\abs{\p{Rz}_i} \leq \norm{R_i}_2 \norm{z}_2 \leq n$, by Cauchy-Schwarz and the
    bounded rows, hence by our assumption on the lower bound of $\norm{Rz}_2$,
    \begin{align*}
        \norm{w}_{\infty} = \frac{\sqrt{n}}{\norm{(Rz)^+}_2}  \norm{(Rz)^+}_{\infty}
        \leq  \frac{n^{3/2}}{ \frac{1}{\sqrt{2}\, C \,}\varepsilon n^{3/2}} = \frac{\sqrt{2}\, C}{\varepsilon} \enspace,
    \end{align*}
    and therefore $\widetilde w$ takes at most $L = O\p{\log \norm{w}_{\infty}} = O(\log \varepsilon^{-1})$ distinct nonzero values.

    We then bound the inner product.
    Since $\widetilde w$ is supported on the support of $(Rz)^+$, where $Rz$ and $(Rz)^+$ agree, and since
    $(Rz)^+ = \frac{\Vert (Rz)^+ \Vert_2}{\sqrt{n}} w$,
    \begin{align*}
        \langle \widetilde w z^\top, R \rangle &= \sum_{i \in [n]} \widetilde w_i \p{R z}_i
        = \langle G(w), (Rz)^+ \rangle
        = \frac{\norm{(Rz)^+}_2}{\sqrt{n}} \langle G(w), w \rangle  \\
        &\geq \frac{\frac{1}{\sqrt{2} C } \varepsilon n^{3/2}}{\sqrt{n}} \frac{3}{8} n  \geq \frac{1}{4C} \varepsilon n^{2}
        \enspace.
    \end{align*}
    
    Finally $G(w) \leq w$ entrywise, so that $\norm{\widetilde w}_2 \leq \norm{w}_2 = \sqrt{n}$.
\end{proof}

\begin{proof}[Proof of Lemma~\ref{lem:main_convert_singular_cut_geometric}]
We know $R, R^\top$ satisfy the matrix invariant~\eqref{eq:bounded_line_col_norms}
and that we are given a unit vector $v$ such that $\norm{R v}_2 \geq \frac{1}{16}\varepsilon n$.

Since the invariant also holds for $R^\top$, we can apply Lemma~\ref{lem:round_geometric} twice.
The first application, to $\sqrt{n} \, v$, which lifts $v$ to the scale of cut vectors and satisfies
$\norm{R \sqrt{n} \, v}_2 \geq \frac{1}{16} \varepsilon n^{3/2}$, yields $\widetilde u$ with
$\langle \widetilde u \, (\sqrt{n}\, v)^\top, R \rangle \geq \frac{1}{64} \varepsilon n^2$.
The second one, to $R^\top$ and $\widetilde u$, is legitimate since
\begin{align*}
    \norm{R^\top \widetilde u}_2 \geq \frac{ \langle \sqrt{n} \,  v, R^\top \widetilde u \rangle} {\norm{ \sqrt{n} \, v}_2}
    = \frac{\langle \sqrt{n} \, \widetilde u v^\top, R \rangle}{\sqrt{n}} \geq \frac{1}{64} \varepsilon n^{3/2} \enspace.
\end{align*}
Therefore,
we find vectors $\widetilde u, \widetilde v$, each of $\ell_2$ norm at most $\sqrt{n}$ and taking at most
$L = O(\log \varepsilon^{-1})$ distinct nonzero values, such that
\begin{align*}
    \langle \widetilde u \widetilde v^\top, R \rangle \geq \frac{1}{C} \varepsilon n^2 \enspace,
\end{align*}
where each application multiplies the constant by $4$, so that $C = 4^2 \cdot 16$.
Running time is dominated by the two matrix-vector products $Rv$ and $R^\top \widetilde u$, giving $O(n^2)$.
\end{proof}

\subsection{Maintaining the Matrix Invariant}
\label{sec:invariant_geometric}
The last step prunes $\widetilde u, \widetilde v$ by zeroing out entries that contribute too little to the witness, losing another constant factor,
so that subtracting the resulting rank-one matrix preserves the row and column norm bounds~\eqref{eq:bounded_line_col_norms}.
Without loss of generality, the following lemma is stated when $\langle \widetilde u \widetilde v^\top, R \rangle$ is positive. When it is negative, the subgradient step adds the $\eta$ term instead, which is equivalent when changing signs.
\begin{lemma}
    \label{lem:maintain_invariant_geometric}
    There exists an algorithm which, given matrix $R$ with bounded rows and columns as in~\eqref{eq:bounded_line_col_norms},
    vectors $\widetilde u, \widetilde v$ as in Lemma~\ref{lem:main_convert_singular_cut_geometric}
    such that $\langle \widetilde u \widetilde v^\top, R \rangle \geq \rho n^2$ for some $\rho > 0$,
    and any parameter $0 < \eta \leq \frac{\rho}{2}$, outputs
    vectors $\widehat u, \widehat v$, obtained by zeroing out some of their entries, such that:
    \begin{itemize}
        \item The matrix $R - \eta \widehat u \widehat v^\top$ also has bounded rows and columns, as in~\eqref{eq:bounded_line_col_norms}.
        \item $\langle \widehat u \widehat v^\top, R \rangle \geq \frac{\rho}{2} n^2$
        \item $\widehat u, \widehat v$ take at most as many distinct nonzero values as
$\widetilde u, \widetilde v$, since entries are only zeroed out.
    \end{itemize}
\end{lemma}
\begin{proof}
    We start with a description of the algorithm.
    Initialize $\widehat u = \widetilde u$, $\widehat v = \widetilde v$, and compute the contributions of the rows and
    of the columns to $\langle \widehat u \widehat v^\top, R \rangle$,
    \begin{align*}
        l_i &= \widehat u_i \sum_{j \in [n]} R_{ij} \widehat v_j\,,\\
        m_j &= \widehat v_j \sum_{i \in [n]} \widehat u_i R_{ij}\,,
    \end{align*}
    with two matrix-vector products, so that $\langle \widehat u \widehat v^\top, R \rangle = \sum_{i \in [n]} l_i = \sum_{j \in [n]} m_j$.
    As long as some $i$ has $l_i < \frac{\rho n}{4} \widehat u_i^2$, or some $j$ has $m_j < \frac{\rho n}{4} \widehat v_j^2$,
    we zero out that entry and update the contributions in $O(n)$.
    Weighting the threshold by $\widehat u_i^2$ makes the total loss telescope against $\sum_{i \in [n]} \widetilde u_i^2 = \norm{\widetilde u}_2^2 \leq n$ below.
    Locating a violating entry takes $O(n)$ by scanning the contributions, and since every entry is
    zeroed out at most once, there are at most $2n$ removals, so the running time is $O(n^2)$.

    Next we prove correctness.
    Zeroing out entry $i$ decreases $\langle \widehat u \widehat v^\top, R \rangle$ by exactly its current contribution,
    which is less than $\frac{\rho n}{4} \widehat u_i^2$.
    Since every entry is zeroed out at most once, and $\sum_{i \in [n]} \widetilde u_i^2 = \norm{\widetilde u}_2^2 \leq n$,
    the total loss over the rows is at most $\frac{\rho n^2}{4}$, and analogously for the columns.
    Hence, we have that
    $$\langle \widehat u \widehat v^\top, R \rangle \geq \rho n^2 - \frac{\rho}{2} n^2 \geq \frac{\rho}{2} n^2 \enspace,$$
    which implies that $\widehat u, \widehat v$ still provide a good approximation.

    It remains to check that for each row or column, the $\ell_2$ norm remains bounded after the update.
    Without loss of generality, we explain the analysis for rows. The same idea applies for columns.
    Consider some $i \in [n]$.
    \begin{itemize}
        \item If $\widehat u_i = 0$, row $i$ does not change in $R - \eta \widehat u \widehat v^\top$.
        Since $\norm{R_i}_2 \leq \sqrt{n}$, it remains bounded.
        \item If $\widehat u_i \neq 0$, then, since the pruning algorithm has terminated, $l_i \geq \frac{\rho n}{4} \widehat u_i^2$
        with respect to the returned $\widehat v$, and we have:
        \begin{align*}
        \norm{\p{R - \eta \widehat u \widehat v^\top}_i}_2^2 &= \sum_{j \in [n]} \p{R_{ij} - \eta \widehat u_i \widehat v_j}^2 \\
        &= \sum_{j \in [n]} R_{ij}^2 - 2 \eta l_i + \eta^2 \widehat u_i^2 \norm{\widehat v}_2^2 \\
        &\leq n - \widehat u_i^2 n \p{\frac{\eta \rho}{2} - \eta^2} \\
        &\leq n
    \end{align*}
    where we used $\norm{\widehat v}_2^2 \leq n$ and $\eta \leq \frac{\rho}{2}$,
    implying that each row remains bounded.
    \end{itemize}
\end{proof}

%!TEX root = main.tex

\subsection{Putting Everything Together}
\label{sec:putting_together}
We now combine the previous algorithms, as summarized in Algorithm~\ref{alg:fk}.
The process is simple: as long as we find a unit vector
$v$ certifying that $\sigma_{\max}(R) \geq \frac{1}{16} \varepsilon n$ for the residual $R = A - X_t$, we round it to the vectors
$\widehat u_t, \widehat v_t$, and subtract $\eta\, \widehat u_t \widehat v_t^\top$ from the residual.
The subgradient method is robust to this approximation
and still converges in $O(\frac{1}{\varepsilon^2})$ iterations,
by the same argument as in Section~\ref{sec:existence}. The algorithm is guaranteed to always return a solution within the prescribed number of iterations.

\begin{algorithm}[H]
\caption{Deterministic Frieze-Kannan decomposition}
\label{alg:fk}
\begin{algorithmic}[1]
\State Construct the universal sparsifier $\expanderMatrixS$ for $\delta = \frac{\varepsilon^2}{16}$ \Comment{Theorem~\ref{thm:spectral_sparsification}}
\State $X_0 \gets \mathbb{0}$
\For{$t = 0, 1, \ldots, T-1$, where $T = \ceil{4C^2\varepsilon^{-2}}$}
    \State $R \gets A - X_t$
    \State Certify that $\norm{R}_2 < \varepsilon n$, or obtain a large right singular vector $v$ \Comment{Lemma~\ref{lem:approx_spectral}}
    \If{certified}
        \State \Return $X_t$ \Comment{then $\norm{R}_{\square} \leq \varepsilon n^2$, by Lemma~\ref{lem:spectral_cut_norm_relation}}
    \EndIf
    \State $\widetilde u, \widetilde v \gets$ geometric rounding of $v$ \Comment{Lemma~\ref{lem:main_convert_singular_cut_geometric}}
    \State $\widehat u, \widehat v \gets$ prune $\widetilde u, \widetilde v$ to maintain the invariant \Comment{Lemma~\ref{lem:maintain_invariant_geometric}}
    \State $X_{t+1} \gets X_t + \eta\, \widehat u \widehat v^\top$, \; $\eta = \frac{\varepsilon}{2C}$
\EndFor
\State \Return $X_T$
\end{algorithmic}
\end{algorithm}

The following lemma combines the previous algorithms into the oracle used at each step of the subgradient method.
\begin{lemma}
    \label{lem:final_approx}
    There exists an algorithm which, given $0<\varepsilon < 1$ and matrix $R$ with bounded rows and columns as in~\eqref{eq:bounded_line_col_norms}, as well as a universal sparsifier $\expanderMatrixS$ for $\delta = \frac{\varepsilon^2}{16}$,
     achieves in deterministic time
    $\widetilde{O}(n^2 \varepsilon^{-4})$ one of the following:
    \begin{itemize}
        \item Correctly states that $\norm{R}_{\square} \leq \varepsilon n^2$.
        \item Outputs vectors $\widehat u, \widehat v$ with $\norm{\widehat u}_2, \norm{\widehat v}_2 \leq \sqrt{n}$,
        each taking at most $L = O(\log \varepsilon^{-1})$ distinct nonzero values, such that
        ${\langle \widehat u \widehat v^\top, R \rangle} \geq \frac{1}{2C} \varepsilon n^2$.
        Moreover,
        modifying $R$ by
        $- \eta\, \widehat u \widehat v^\top$ with $0 < \eta \leq \frac{\varepsilon}{2C}$
        maintains the bounded rows and columns of $R$.
    \end{itemize}
\end{lemma}
\begin{proof}
    The algorithm is nothing more than the chaining of the previous lemmas performed in steps
    $5$--$10$ of Algorithm~\ref{alg:fk}: Lemma~\ref{lem:approx_spectral} certifies or produces a singular vector,
    Lemma~\ref{lem:main_convert_singular_cut_geometric} rounds it, and Lemma~\ref{lem:maintain_invariant_geometric} prunes the result.
    It remains to record what these lemmas are instantiated with.

    If Lemma~\ref{lem:approx_spectral} states that $\sigma_{\max}(R) < \varepsilon n$, then $\norm{R}_{\square} \leq \varepsilon n^2$
    by Lemma~\ref{lem:spectral_cut_norm_relation}, which is the first case.
    Otherwise it produces a unit vector $v$ with $\norm{Rv}_2 \geq \frac{1}{16} \varepsilon n$, so
    Lemma~\ref{lem:main_convert_singular_cut_geometric} applies and yields $\widetilde u, \widetilde v$ with
    $\langle \widetilde u \widetilde v^\top, R \rangle \geq \frac{1}{C} \varepsilon n^2$.
    We then invoke Lemma~\ref{lem:maintain_invariant_geometric} with $\rho = \frac{\varepsilon}{C}$, which gives both
    guarantees of the second case, the second one for any $\eta \leq \frac{\rho}{2} = \frac{\varepsilon}{2C}$.
    Since $\widehat u, \widehat v$ are obtained by zeroing out entries of $\widetilde u, \widetilde v$, we also have
    $\norm{\widehat u}_2 \leq \norm{\widetilde u}_2 \leq \sqrt{n}$, and likewise for $\widehat v$.
    Running time is dominated by Lemma~\ref{lem:approx_spectral}, which is $\widetilde{O}(n^2 \varepsilon^{-4})$;
    the remaining steps take $O(n^2)$.
\end{proof}

Running the subgradient method with this oracle yields our main algorithmic contribution, Theorem~\ref{main:thm}.
\begin{proof}[Proof of Theorem~\ref{main:thm}]
We seek to apply a version of the subgradient descent from Lemma~\ref{lem:subgradient_descent} for the same objective function $f(X) = \norm{A - X}_\square$ and error term $\varepsilon n^2$, where $A$ is the input matrix.
Since we do not receive true subgradients, as Lemma~\ref{lem:subgradient_descent} requires, we have to make sure that the method is robust enough to accommodate errors, as guaranteed by Lemma~\ref{lem:final_approx}. The proof is almost identical to that of Lemma~\ref{lem:subgradient_descent}.

At each iteration $t$, we invoke the algorithm from Lemma~\ref{lem:final_approx} on the residual $R = A - X_t$, which is the matrix the invariant~\eqref{eq:bounded_line_col_norms} is maintained for, that is, every row and column of $R$ has $\ell_2$ norm at most $\sqrt{n}$.
The algorithm either certifies that $\norm{A - X_t}_\square \leq \varepsilon n^2$, which implies that the algorithm finished, or outputs vectors $\widehat u_t, \widehat v_t$, giving the update direction
$\widetilde{G}_t = \widehat u_t \widehat v_t^\top$, such that
\[
\langle \widetilde{G}_t, A - X_t \rangle = \langle \widehat u_t \widehat v_t^\top, A - X_t \rangle \geq \frac{1}{2C}\varepsilon n^2\,.
\]
Moreover, $\norm{\widetilde{G}_t}_F = \norm{\widehat u_t}_2 \norm{\widehat v_t}_2 \leq n$ by Lemma~\ref{lem:final_approx}, matching the bound on the Frobenius norm of the exact subgradients~\eqref{eq:subgradients_def}.
Following the same analysis based on the squared $\ell_2$ norm of the distance to optimum we have that, provided the algorithm has not finished already, the new iterate
\[
X_{t+1} = X_t + \eta \widetilde{G}_t
\]
satisfies
\begin{align*}
     \norm{X_{t+1} - A}_F^2  &=  \norm{X_t - A}_F^2 - 2\eta \langle \widetilde{G}_t, A-X_t \rangle + \eta^2 \|\widetilde{G}_t\|_F^2 \\
     & \leq \norm{X_t - A}_F^2 - 2 \eta \cdot \frac{1}{2C} \varepsilon n^2 + \eta^2 n^2 \\
   &                         \leq \norm{X_t - A}_F^2 - \frac{1}{4 C^2} \varepsilon^2 n^2\,,
\end{align*}
when setting $\eta = \frac{\varepsilon}{2C}$.

Also note that after each iteration the updated residual is $A - X_{t+1} = (A - X_t) - \eta\, \widehat u_t \widehat v_t^\top$, and since $\eta = \frac{\varepsilon}{2C}$, it again has all rows and columns of $\ell_2$ norm at most $\sqrt{n}$, per Lemma~\ref{lem:final_approx}, so the invariant is maintained at the next iteration.
Since $X_0=\mathbb{0}$, the initial squared distance is at most $n^2$. If all $T=\ceil{4C^2\varepsilon^{-2}}$ updates occur, the potential bound gives
\[
    \norm{X_T-A}_F^2\leq n^2-\frac{T\varepsilon^2n^2}{4C^2}\leq 0\,.
\]
Thus $X_T=A$, and the final return is valid even if the algorithm does not stop earlier. Let $k\leq T$ be the number of updates actually performed.

Finally, writing $\widehat u_t = \sum_{i \in [L]} a^t_i \boldone_{S^t_i}$ and $\widehat v_t = \sum_{j \in [L]} b^t_j \boldone_{T^t_j}$ as after Lemma~\ref{lem:main_convert_singular_cut_geometric}, the final iterate approximating $A$ is
\begin{align*}
    X_k = \sum_{t=0}^{k-1} \eta\, \widehat u_t \widehat v_t^\top
        = \sum_{t=0}^{k-1} \sum_{i, j \in [L]} \eta\, a^t_i b^t_j\, \boldone_{S^t_i} \boldone_{T^t_j}^\top \enspace,
\end{align*}
a sum of $k = O(\varepsilon^{-2})$ update directions, each itself a sum of at most $L^2$ cut matrices,
so the decomposition has width $s = O\p{\frac{\log^2 \varepsilon^{-1}}{\varepsilon^2}}$. Writing down this expansion
takes $O(n + L^2)$ per iteration, a lower order term.
Moreover, since the grid values satisfy $\abs{a^t_i}, \abs{b^t_j} = O(\varepsilon^{-1})$, independently of $n$,
each coefficient satisfies $\abs{\eta\, a^t_i b^t_j} = O(\varepsilon^{-1})$.

The running time is $O(n \varepsilon^{-4} + \varepsilon^{-O(1)})$ to construct the expander for
Theorem~\ref{thm:spectral_sparsification} and
$\widetilde{O}(n^2 \varepsilon^{-4})$ per iteration.
Since we converge in $O(\frac{1}{\varepsilon^2})$ iterations, and the one-off expander construction
contributes the lower order term $O(n\varepsilon^{-4})$, we obtain
the final $\widetilde{O}(n^2 \varepsilon^{-6} + \varepsilon^{-O(1)})$ deterministic runtime.
\end{proof}

%!TEX root = main.tex

\section{Extensions and Generalizations}\label{sec:generalizations}
The subgradient descent based scheme can be generalized to broader settings. For example, when the input graph is not dense, the regularity lemma still provides an approximate decomposition into cut matrices, but the width of the decomposition depends on the graph's density. On a different note, the same argument can be made for tensors. All of these follow from a more general meta-theorem, which parallels the main theorem of~\cite{trevisan2009regularity}, which was given in the language of computational indistinguishability.

\begin{theorem}\label{thm:metathm}
Let $\mathcal{F} \subseteq \mathbb{R}^n$ be a compact family of vectors, and let $u \in \mathbb{R}^n$ be a vector satisfying $\|u\|_2^2 \leq m$. Suppose that for all $v \in \mathcal{F}$, $\|v\|_2^2 \leq n$. Then for any $\varepsilon > 0$ there exists $s=O((n/m) \varepsilon^{-2})$, scalars $c_1,\dots,c_s \in \{\pm \varepsilon m/n\}$ and vectors $v_1, \dots, v_s \in \mathcal{F}$ such that
\[
\widetilde{u} = \sum_{i=1}^s c_i v_i
\]
satisfies
\[
\max_{v\in\mathcal{F}} \vert\langle u-\widetilde{u}, v\rangle\vert \leq \varepsilon m\,.
\]
\end{theorem} 
\begin{proof}
    Define the convex objective
    \[
    f(x) = \max_{v \in \mathcal{F}} \left\vert \langle u - x, v \rangle\right\vert\,,
    \]
    and let
    \[
    v_x \in \arg \max_{v \in \mathcal{F}} \left\vert \langle u - x, v \rangle\right\vert \,.
    \]
    By the envelope theorem we can compute subgradients
    \[
    s_x \cdot v_x \in \partial f(x)\,,
    \]
    where $s_x = -\sign(\langle u - x, v_x \rangle)$. Note that the squared $\ell_2$ norm of the subgradient is at most $n$, by the hypothesis. Therefore by applying Lemma~\ref{lem:subgradient_descent} using the all-zeros vector as initial point, and $u$ as target, with $R^2 \leq m$ and $L^2 \leq n$, in $O\left(\frac{mn}{\varepsilon^2 m^2}\right) = O\left(\frac{n}{m} \cdot \frac{1}{\varepsilon^2}\right)$ iterations we obtain an iterate
    \[
    \widetilde{u} = \sum_{t=1}^s \frac{\varepsilon m \cdot (-s_{x_{t-1}})}{n} v_{x_{t-1}}
    \]
    satisfying the desired condition.
\end{proof} 

Using this theorem we can provide a set of natural extensions.

\subsection{Weak Regularity for Non-Dense Graphs}

While the standard regularity lemma bounds the cut norm of the approximation error relative to the square of the number of vertices, this guarantee is often too weak for algorithmic purposes. Frieze and Kannan showed that their decomposition yields additive approximation schemes for a broad class of dense problems, including Max Cut, Bisection, and the Quadratic Assignment Problem, and thus provided a unifying explanation for the algorithmic tractability of dense instances.

The picture changes, however, once we consider graphs that are only moderately dense. The approximation schemes derived from the FK decomposition are in fact additive approximations: they incur an error of $O(\varepsilon n^2)$, which is acceptable when the optimum is $\Omega(n^2)$, as in the dense setting. In that case, one can solve the problem exactly on the low-rank FK decomposition, which yields an $O(\varepsilon n^2)$-additive error on the original instance. This approach effectively reduces the instance to a graph on $2^{O(1/\varepsilon^2)}$ vertices. 
In sparser regimes, though, achieving meaningful guarantees requires tighter control over the cut norm. In particular, we need the approximation error to scale with the actual weight of the input rather than with $n^2$. 

A first attempt at achieving this yields the following theorem:

\begin{theorem}[Sparser FK-Regularity]
    Let $G$ be any weighted graph with $n$ vertices and $m$ edges, each with value in $[-1, 1]$, and let $A$ be its adjacency matrix. Given a scalar $0 < \varepsilon <1$, the empty sum suffices when $m=0$. Otherwise,
there exists $s = O\p{\frac{1}{\varepsilon^2 } \cdot  \frac{n^2}{m}}$ 
    and triples $(S_1,T_1, c_1), (S_2, T_2, c_2), \ldots, (S_s, T_s, c_s)$, with $S_i \subseteq V, T_i \subseteq V$ and $c_i = \pm \varepsilon m/n^2$,
    such that 
    \begin{align*}
    \norm{A - \sum_{i \in [s]}c_i \boldone_{S_i} \boldone_{T_i}^\top}_{\square} \leq \varepsilon m \enspace.
    \end{align*}
\end{theorem}

\begin{proof}
For $m=0$, we have $A=0$. Assume henceforth that $m>0$. Let $u$ be the linearization of $A$, and let $\mathcal{F}$ consist of the linearizations of the indicator matrices $\boldone_S\boldone_T^\top$, for $S,T\subseteq V$. Each edge contributes at most two to $\norm{A}_F^2$, so $\norm{u}_2^2\leq 2m$. Every vector in $\mathcal{F}$ has squared Euclidean norm at most $n^2$.

Apply Theorem~\ref{thm:metathm} in dimension $n^2$, with its energy parameter set to $2m$ and its accuracy parameter set to $\varepsilon/2$. The resulting coefficients have magnitude $\varepsilon m/n^2$, and the error is at most $\varepsilon m$. The number of terms is
\[
    s=O\left(\frac{n^2}{2m}(\varepsilon/2)^{-2}\right)
    =O\left(\frac{n^2}{m\varepsilon^2}\right)\,.
\]
\end{proof}

This, however, turns out to be insufficient for achieving any meaningful results, unless the graph has only slightly below $\Omega(n^2)$ edges. This issue will be mitigated later in Section~\ref{sec:stronger}, where we use a more general iterative method.

\subsection{Weak Regularity for Tensors}
In fact one can ask whether similar decompositions exist in the case of tensors, since it would naturally extend the regularity lemma to hypergraphs. Such a decomposition was proved by Kalyanasundaram and Marcus~\cite{kalyanasundaram2007singular}. Here we obtain an existential proof for approximating a tensor with $O(\varepsilon^{-2})$ rank-1 components.

\begin{definition} Given a $d$-dimensional tensor $T\in [-1,1]^{[n]^d}$, we define its cut norm as
\[ \norm{T}_\square  = \max_{V^1 \subseteq [n], \dots V^d \subseteq [n]} \abs{\sum_{i_1 \in V^1,\dots, i_d \in V^d} T_{i_1,\dots,i_d} }\,.
\]
\end{definition}
Applying our method, we can prove the following general theorem:
\begin{theorem}[Tensor FK-Regularity]
    Let $T$ be any $d$-dimensional tensor with values in $[-1, 1]$. Given a scalar $ 0 < \varepsilon <1$,
there exists $s = O\p{\frac{1}{\varepsilon^2 }}$ and tuples 
     $(V_1^1,\dots, V_1^d, c_1)$, $(V_2^1, \dots, V_2^d, c_2)$, $\ldots$, $(V_s^1,\dots,V_s^d, c_s)$, with $V_i^j \subseteq [n]$ and $c_i = \pm \varepsilon$,
    such that 
    \begin{align*}
    \norm{T - \sum_{i \in [s]}c_i \boldone_{V_i^1} \otimes \dots \otimes \boldone_{V_i^d}}_{\square} \leq \varepsilon n^d \enspace.
    \end{align*}
\end{theorem}

\begin{proof}
Apply Theorem~\ref{thm:metathm}, where $u$ denotes a linearization of the input tensor $T$, and $\mathcal{F}$ denotes (linearizations of) the set of $d$ dimensional tensors $\boldone_{V^1} \otimes \dots \otimes \boldone_{V^d}$, where $V^j$ are subsets of the ground set  $[n]$.
\end{proof}

\subsection{Stronger Weak Regularity with a Mirror Map}\label{sec:stronger}
\begin{theorem}\label{thm:mirror_metathm}
Let $G : \mathbb{R}^n \rightarrow \mathbb{R}$ be a $\beta$-smooth function w.r.t. a norm $\|\cdot\|$.
Let $\mathcal{F} \subseteq \mathbb{R}^n$ be a family of vectors, and let $u \in \mathbb{R}^n$ be a vector such that the Fenchel dual $G^*(u)$ is defined. Suppose that for all $v \in \mathcal{F}$, $\|v\|^2 \leq B$. Then for any $\varepsilon > 0$ and any scale $m > 0$ there exists $s=O\left(\frac{(G^*(u) + G(0))\cdot \beta B}{\varepsilon^2 m^2}\right)$, scalars $c_1,\dots,c_s \in \{\pm \varepsilon m / (\beta B) \}$ and vectors $v_1, \dots, v_s \in \mathcal{F}$ such that
\[
\widetilde{u} = \nabla G\left(\sum_{i=1}^s c_i v_i\right)
\]
satisfies
\[
\max_{v\in\mathcal{F}} \vert\langle u-\widetilde{u}, v\rangle\vert \leq \varepsilon m\,.
\]
\end{theorem} 
\begin{proof}
Due to the smoothness of $G$ we have that $G(x+\delta) \leq G(x) + \langle \nabla G(x), \delta \rangle + \frac{\beta}{2} \|\delta \|^2$.
By iteratively applying this inequality, we obtain
\[
G\left(-\eta \sum_{t=1}^T g_t\right) \leq G(0) -\eta \sum_{t=1}^T \left\langle \nabla G\left(-\eta \sum_{i=1}^{t-1} g_i\right), g_t\right\rangle + \frac{\beta \eta^2}{2} \sum_{t=1}^T \|g_t\|^2\,.
\]
Furthermore by the definition of the convex conjugate
\[
\left\langle -\eta \sum_{t=1}^T g_t, u\right\rangle - G^*(u) \leq G\left(-\eta \sum_{t=1}^T g_t\right)\,.
\]
Combining the two we obtain:
\[
\eta \sum_{t=1}^T \left\langle \nabla G\left(-\eta \sum_{i=1}^{t-1} g_i\right)- u, g_t\right\rangle \leq G^*(u) + G(0)+ \sum_{t=1}^T \frac{\beta \eta^2}{2} \|g_t\|^2\,,
\]
from where we conclude that
\[
\widetilde{u}_t = \nabla G\left(-\eta \sum_{i=1}^{t-1} g_i\right)
\]
satisfies
\begin{equation}\label{eq:md}
\sum_{t=1}^T \langle \widetilde{u}_t  - u, g_t\rangle \leq \frac{G^*(u)+G(0)}{\eta} + \frac{\eta \beta}{2} \sum_{t=1}^T \|g_t\|^2\,.
\end{equation}
Note that this inequality holds for any choice of $\{g_t\}_{t=1}^T$.  Now let $g_t \in \pm \mathcal{F}$ such that
\[
\langle \widetilde{u}_t  - u, g_t\rangle = \max_{v \in \pm\mathcal{F}} \left|\langle u- \widetilde{u}_t, v\rangle\right|\,,
\]
in other words $g_t$ is the vector certifying suboptimality of the current solution.

Let us prove that this iteration terminates fast. At each iteration, there are two possibilities. Either the inner product $\langle \widetilde{u}_t - u, g_t\rangle \leq \varepsilon m$, in which case we are done, or the left hand side of~\eqref{eq:md} increases by at least $\varepsilon m$, while the right hand side of~\eqref{eq:md} increases by at most $\frac{\eta\beta}{2} \cdot B$. Setting $\eta = \varepsilon m / (\beta B)$, we force the increase of the left hand side to be by at least $\varepsilon m /2$ larger than the increase of the right hand side, in each iteration. Therefore this can only happen at most 
\[
\frac{G^*(u) + G(0)}{\eta} \cdot \frac{2}{\varepsilon m} = \frac{(G^*(u) + G(0))\cdot \beta B}{\varepsilon m} \cdot \frac{2}{\varepsilon m}
= \frac{2(G^*(u) + G(0))\cdot \beta B}{\varepsilon^2 m^2}
\]
times.

\end{proof} 
As a corollary we can provide an entropy-regularized version of the regularity lemma. For simplicity, we state it for unweighted graphs.
\begin{corollary}
    Let $G$ be any unweighted graph with $n$ vertices and $m$ edges, and let $A$ be its adjacency matrix. Given a scalar $0 < \varepsilon <1$, the empty sum suffices when $m=0$. Otherwise,
there exists $s = O\p{\frac{1}{\varepsilon^2 } \cdot  \ln({n^2}/{2m})}$ 
    and triples $(S_1,T_1, c_1)$, $(S_2, T_2, c_2)$, $\ldots$, $(S_s, T_s, c_s)$, with $S_i \subseteq V, T_i \subseteq V$ and $c_i = \pm \varepsilon$,
    such that 
    \begin{align*}
    \norm{A -  \frac{2m}{Z}\cdot \exp\left( \sum_{i \in [s]}c_i \boldone_{S_i} \boldone_{T_i}^\top\right)}_{\square} \leq \varepsilon m \enspace\,,
    \end{align*}
    where $Z$ is an appropriate normalization constant.

\end{corollary}
\begin{proof}
For $m=0$, take $s=0$ and $Z=n^2$, giving the zero matrix. Assume henceforth that $m>0$, and set $u=A/(2m)$. We identify matrices with vectors in $\mathbb{R}^{n^2}$, so $u$ belongs to the probability simplex. Let $G^*(r)=\sum_{i,j}r_{ij}\ln r_{ij}$ on this simplex, with $0\ln 0=0$, and let $G^*(r)=+\infty$ outside it. Its Fenchel dual is
\[
    G(x)=\ln\sum_{i,j}\exp(x_{ij})\,.
\]
Since $u$ is uniform on the $2m$ nonzero entries of $A$, we have
\[
    G^*(u)+G(0)=\ln\left(\frac{n^2}{2m}\right)\,.
\]

We use the iteration from the proof of Theorem~\ref{thm:mirror_metathm}, with $\mathcal{F}=\{\boldone_S\boldone_T^\top:S,T\subseteq[n]\}$, step size $\eta=\varepsilon$, and stopping threshold $\varepsilon/2$. To justify this step size, we use a sharper smoothness bound along the update directions. For $g\in\pm\mathcal{F}$, the second derivative of $\alpha\mapsto G(x+\alpha g)$ is the variance of the entries of $g$ under the probability distribution $\nabla G(x+\alpha g)$. These entries lie in an interval of length one, so this variance is at most $1/4$. Consequently,
\[
    G(x+\alpha g)\leq G(x)+\alpha\langle\nabla G(x),g\rangle+\frac{\alpha^2}{8}\,.
\]
Using this inequality in the derivation of~\eqref{eq:md}, with $\eta=\varepsilon$, gives
\[
    \sum_{t=1}^T\langle\widetilde{u}_t-u,g_t\rangle
    \leq\frac{G^*(u)+G(0)}{\varepsilon}+\frac{\varepsilon T}{8}\,.
\]
At every iteration before termination, choose $g_t\in\pm\mathcal{F}$ attaining the cut norm of $\widetilde{u}_t-u$, with sign chosen so that the inner product is positive. Each summand on the left is then greater than $\varepsilon/2$. Thus the number of updates is
\[
    s=O\left(\frac{\ln(n^2/(2m))}{\varepsilon^2}\right)\,.
\]
Each update adds a signed cut matrix with coefficient of magnitude $\varepsilon$ to the argument of $\nabla G$. The returned normalized approximation therefore has the form
\[
    \widetilde{X}=\frac{1}{Z}\exp\left(\sum_{i=1}^s c_i\boldone_{S_i}\boldone_{T_i}^\top\right)\,,
\]
where $c_i\in\{\pm\varepsilon\}$ and $Z$ is the sum of the entries of the exponential. At termination, $\norm{u-\widetilde{X}}_{\square}\leq\varepsilon/2$, so multiplying by $2m$ gives the claimed error $\varepsilon m$.
\end{proof}

Note that $\exp$ is applied pointwise. Hence the coarsest common refinement of $\widetilde{X}$ is the same as the coarsest common refinement of $\sum_{i=1}^s c_i \boldone_{S_i}\boldone_{T_i}^\top$. Hence this refinement contains $4^{O(\ln(n^2/m) \varepsilon^{-2})}$ parts. Per~\cite{frieze1999quick} (section 5.1), this is $2\varepsilon$-FK regular, so the resulting decomposition can be used in approximation algorithms.  Just like we did in the proof of Theorem~\ref{main:thm}, this can be easily adjusted to accommodate an approximation for the cut norm. Thus using the algorithm of~\cite{Alon2006CutNorm} we obtain a decomposition where the number of terms blows up only by a constant factor. Further, we expect that this algorithm can be efficiently implemented in deterministic time using the techniques developed in Section~\ref{sec:algorithms}, as the only challenging part is to ensure that the row and column norm invariants we prove in Section~\ref{sec:invariant_geometric} are maintained.

\paragraph{AI Disclosure.} We used generative AI tools to improve the clarity and presentation of the manuscript and to explore possible strategies for improving the width of the decomposition from $O(\varepsilon^{-4})$ to $O(\varepsilon^{-2}\log^2(1/\varepsilon))$. All AI-generated suggestions were
critically evaluated by the authors, and all mathematical arguments,
proofs, and claims were independently checked and verified by the
authors, who take full responsibility for the final content.

\bibliographystyle{alpha}
\bibliography{refs}

\end{document}